\pdfoutput=1
\documentclass[10pt,twocolumn,letterpaper]{article}

\usepackage[margin=0.68in,columnsep=0.22in]{geometry}
\usepackage{mathptmx}
\usepackage{amsmath,amssymb,amsthm}
\usepackage{graphicx}
\usepackage{booktabs}
\usepackage{tabularx}
\usepackage{xcolor}
\usepackage{microtype}
\usepackage[font=small,labelfont=bf]{caption}
\usepackage{cite}
\usepackage{hyperref}

\definecolor{primary}{RGB}{0,90,156}
\hypersetup{colorlinks=true,linkcolor=primary,citecolor=primary,urlcolor=primary}

\newtheorem{theorem}{Theorem}

\newtheorem{proposition}{Proposition}

\title{\Large\bfseries \textsc{ReComp}: Progress-Preserving Multi-Job Collective Recovery\\over Shared Wide-Area Networks}
\author{
  Huaqing Tu, Jingwei Yang, Xinrong Diao,\\
  Bo Ma, Chao Chen, and Chuanhuang Li\\[4pt]
  \normalsize School of Information and Electronic Engineering, Zhejiang Gongshang University, Hangzhou, China\\
  \normalsize \texttt{jy546604@gmail.com}
}
\date{}

\begin{document}
\maketitle

\begin{abstract}
Geo-distributed machine learning increasingly executes concurrent collective operations (AllReduce, Reduce-Scatter, AllGather) over shared wide-area network (WAN) backbones. When an inter-site fiber cut or Shared Risk Link Group (SRLG) outage strikes mid-collective, existing fault-tolerant collective libraries either roll back to checkpoints or---following datacenter multi-NIC hot-repair designs such as R2CC---reroute interrupted flows over backup paths while keeping logical collective parents fixed. We prove that over shared WANs, fixing logical parents traps in-flight jobs behind the post-failure bottleneck cut, incurring a tight $\Omega(|S|)$ penalty even when paired with an idealized centralized WAN traffic engineering solver (\textsc{FixPar+LoadTE}).

We present \textsc{ReComp}, a unified, progress-preserving recovery framework for multi-job WAN collectives. First, we establish an \emph{edge-reversal duality} that reduces mid-flight AllGather recovery and partition-preserving Reduce-Scatter recovery to a single fractional arborescence-packing problem, solved in milliseconds via primal-dual Multiplicative Weights Updates (MWU) with depth-aware tie-breaking rounding. Second, to mask wide-area control-plane latency ($d_{\text{ctrl}} \in [50,200]$\,ms), we design a \emph{Zero-Stall Byte-Range $[x,L)$ Handoff} protocol enforced by epoch fencing and bitmask-guarded atomic partial-sum merges, guaranteeing zero duplicate payload and exact reduction semantics. Across eight WAN topologies (11--50 nodes), \textsc{ReComp} reduces composite AllReduce recovery time by 16.3\%--57.7\% over WAN-adapted local hot-repair and 10.3\%--27.8\% over \textsc{FixPar+LoadTE}, staying within 0.0\%--0.2\% of exact LP congestion lower bounds on 4/5 LP-tractable topologies while solving 50-node instances in 56.3\,ms (pure Python). End-to-end validation in a local loopback Linux TCP socket prototype paired with a userspace WAN emulator (distinct from live geo-distributed deployment) confirms bit-exact recovery across all trials (+20.1\%/+13.8\% coupled AllReduce speedup; 0\,B duplicate AllGather handoffs), and 40 packet-level \texttt{ns-3.42} \texttt{TCP CUBIC} simulations confirm that full \textsc{ReComp} reduces mean BCT by 19.8\% vs.\ \textsc{HotRepair-WAN} and 17.7\% vs.\ \textsc{FixPar+LoadTE} with 42.8\% fewer router queue drops (while the \textsc{ReComp-Stalled} ablation achieves 21.6\% and 19.5\% mean BCT reductions).
\end{abstract}


\section{Introduction}
Training and serving large foundation models across geographically distributed datacenters requires frequent, high-volume collective operations---principally \textsc{AllReduce}, decomposed into \textsc{Reduce-Scatter} (RS) and \textsc{AllGather} (AG)---over shared wide-area network (WAN) backbones~\cite{teccl,mccs,geoorchestra}. Unlike intra-datacenter Clos fabrics with abundant bisection bandwidth and microsecond control loops, WAN backbones are sparse, heterogeneous, multi-tenant~\cite{b4,swan}, and subject to tens to hundreds of milliseconds of control-plane round-trip time ($d_{\text{ctrl}}$). Because a single gigabyte-scale WAN collective spans one to several seconds, mid-flight fiber cuts or correlated Shared Risk Link Group (SRLG) corridor outages~\cite{ffc,arrow,hedge} frequently interrupt multiple concurrent jobs simultaneously.

Recent fault-tolerant collective libraries, notably R2CC~\cite{r2cc}, eliminate costly job restarts via \emph{HotRepair}: upon detecting a NIC or link failure, endpoints migrate the interrupted flow to a backup path and replay only the unfinished suffix, deferring collective schedule adaptation to subsequent iterations. Meanwhile, WAN peer-churn libraries such as PCCL~\cite{pccl} abort and discard partial progress upon I/O failure. While fixed-parent suffix replay excels in multi-NIC InfiniBand clusters where failures degrade a single host's local NIC pool, applying it to a shared WAN exposes three structural mismatches:
\begin{enumerate}
  \item \textbf{Corridor Cut vs.\ Host-Local NIC Pool:} A WAN fiber or SRLG cut collapses an internal network cut shared across sites whose local NICs remain completely healthy. Keeping the original logical sender-receiver pair forces traffic across the degraded cut even when another site on the receiver's side already holds the chunk (AG) or can aggregate a partial sum locally (RS).
  \item \textbf{Mid-Flight vs.\ Next-Iteration Adaptation:} Because a single WAN collective lasts seconds, waiting until the next collective iteration to adapt leaves all $K$ concurrent in-flight jobs trapped behind the post-failure bottleneck cut.
  \item \textbf{Control-Plane Latency ($d_{\text{ctrl}}$):} Stalling data transfers for 100--200\,ms while a centralized WAN traffic engineering (TE) controller recomputes routes can erase the entire benefit of global optimization.
\end{enumerate}

\textbf{Contributions.} We design \textsc{ReComp} (with ablation variants \textsc{ReComp-Stalled} and \textsc{ReComp-PureMWU}) with four tightly coupled contributions:
\begin{itemize}
  \item \textbf{Cut-Bypassing Theory (Section~\ref{sec:theory}):} We establish an edge-reversal bijection between arborescence-based AG and RS mid-flight recovery plans (Theorem~\ref{thm:duality}) and establish a tight $\Omega(|S|)$ bottleneck-cut separation between fixed-parent WAN TE and multi-source recomposition (Theorem~\ref{thm:gap}), along with symmetric AG/RS non-effective boundary conditions.
  \item \textbf{Unified MWU Solver with Depth-Aware Rounding (Section~\ref{sec:algo}):} We formulate joint AG+RS cross-job recovery with explicit physical-arc mapping as a fractional arborescence-packing LP solved in milliseconds via Multiplicative Weights Updates (Theorem~\ref{thm:mwu}), paired with 2\%-tolerance depth-aware tie-breaking rounding to eliminate serial DAG latency inflation.
  \item \textbf{Zero-Stall Byte-Range $[x,L)$ Handoff \& Safety Invariants (Section~\ref{sec:proto}):} During $[t_f+d_{\text{local}}, t_f+d_{\text{ctrl}}]$, sites optimistically stream over local backup paths and switch seamlessly to global MWU parents at byte offset $x$ (AG) or atomic bitmask checkpoints (RS), preserving all in-flight bytes with zero duplication and monotonically contracting residual per-receiver demand (Proposition~\ref{prop:zerostall}). Five invariants (I1--I5) guarantee bit-exact recovery across 100/100 discrete-event AllReduce trials.
  \item \textbf{Three-Layer Evaluation (Section~\ref{sec:eval}):} We evaluate \textsc{ReComp} across (i) 8 WAN graphs (5 published backbone structures + 3 synthetic multi-region graphs, 11--50 nodes), correlated multi-link failure stress tests ($f=1,2,3$), and $d_{\text{ctrl}}\in[50,200]$\,ms; (ii) a local loopback Linux TCP socket prototype with a userspace WAN emulator (10/10 bit-exact coupled AllReduce and Zero-Stall AG); and (iii) 40 packet-level \texttt{ns-3.42} \texttt{TCP CUBIC} simulations confirming 19.8\%/17.7\% mean BCT reductions and 42.8\% fewer router packet drops for full \textsc{ReComp} (21.6\%/19.5\% for \textsc{ReComp-Stalled}).
\end{itemize}

\section{System Model and Problem Formulation}
\label{sec:model}
We model a shared WAN backbone as an undirected graph $G=(V,E)$, where each full-duplex optical link $\{u,v\}\in E$ comprises two opposing directed arcs $(u,v), (v,u)\in\vec{E}$ with directed capacities $c_e > 0$ (MB/s) and propagation delays $d_e \ge 0$ (ms). A set of $K$ concurrent collective jobs $\{J_1,\dots,J_K\}$ shares $G$. Each job $J_k$ operates over a participant subset $S_k \subseteq V$ ($|S_k|\ge 2$) on a tensor of size $D_k$ partitioned into chunks $m \in \mathcal{P}_k$ of size $w_{k,m}$ (denoted $L \triangleq w_{k,m}$ in Section~\ref{sec:proto}).

At failure time $t_f$, a correlated SRLG event removes $f\ge 1$ undirected links $F\subset E$ (disabling both opposing directed arcs of each failed link), leaving a connected residual graph $G'=(V, E\setminus F)$ with directed arc set $\vec{E}'$. Because each job has partially progressed before $t_f$, its residual state is characterized by:
\begin{itemize}
  \item \textbf{AllGather Residual State:} For each job $k$ and chunk $m$, a non-empty \emph{holder set} $H_{k,m} \subseteq S_k$ already possesses the full chunk, while $M_{k,m} = S_k \setminus H_{k,m}$ still lacks it.
  \item \textbf{Reduce-Scatter Residual State:} For each job $k$ and chunk $m$ with designated root $r_{k,m} \in S_k$, every node $u$ in the \emph{active partial-sum set} $A_{k,m} \subseteq S_k$ holds an exact partial sum $p_u = \sum_{v\in \mathcal{C}_{k,m}(u)} x_v$, where $\{\mathcal{C}_{k,m}(u)\}_{u\in A_{k,m}}$ forms a disjoint partition of $S_k$ ($\bigsqcup_{u\in A_{k,m}} \mathcal{C}_{k,m}(u) = S_k$).
\end{itemize}

\textbf{Objective.} Given $G'$ and all $K$ residual states at $t_f$, construct a valid recovery transfer DAG $\mathcal{T}$ (respecting dependency ordering and exact reduction semantics) subject to local detection delay $d_{\text{local}}$ and centralized control-plane RTT $d_{\text{ctrl}} > d_{\text{local}}$. Under the fluid-flow model, our primary optimization objective minimizes peak directed-arc congestion $\lambda$ (Eq.~\eqref{eq:lp}, governing the bottleneck transfer-time lower bound), while our rounding stage jointly minimizes DAG depth to reduce realized mean and tail block completion time (BCT).

\section{Theoretical Foundations}
\label{sec:theory}
\begin{figure*}[!t]
  \centering
  \includegraphics[width=0.96\textwidth]{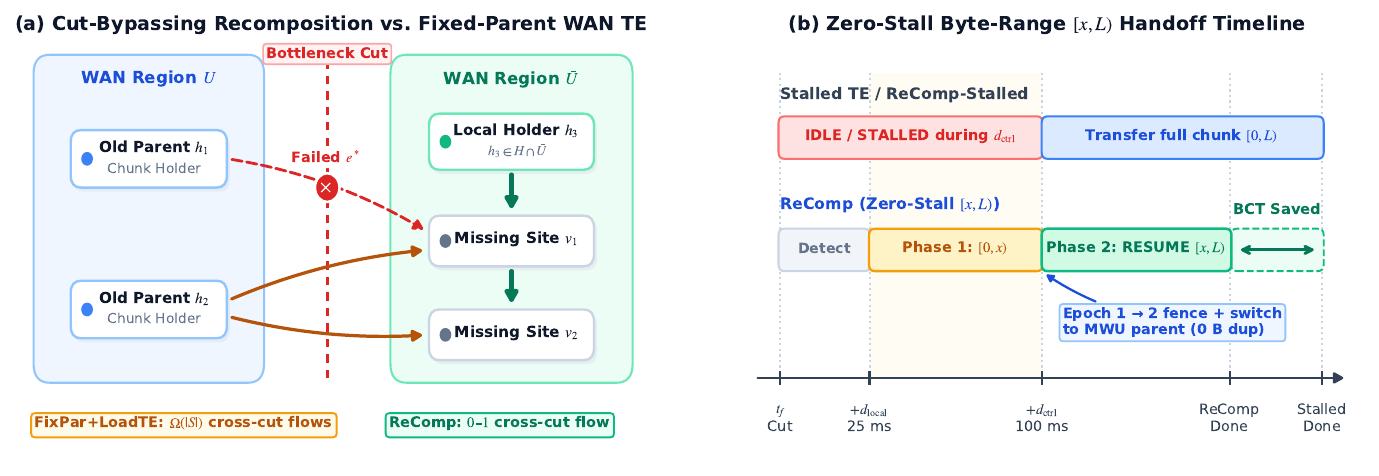}
  \caption{(a) Why fixed-parent WAN TE (\textsc{FixPar+LoadTE}) incurs an $\Omega(|S|)$ bottleneck-cut penalty whereas \textsc{ReComp} keeps traffic local inside $\bar{U}$. (b) Two-phase Zero-Stall byte-range $[x,L)$ handoff timeline eliminating the $d_{\text{ctrl}}-d_{\text{local}}$ stall with zero duplicate payload.}
  \label{fig:mech}
\end{figure*}

\subsection{Unified Edge-Reversal Duality}
\begin{theorem}[Edge-Reversal Duality \& Zero Double Counting]
\label{thm:duality}
For any chunk $(k,m)$ in residual graph $G'$ under unsplittable chunk-level forwarding:
\begin{enumerate}
  \item A valid mid-flight \textbf{AllGather} recovery plan is a directed out-arborescence $T^{\text{AG}}_{k,m}$ in $G'$ augmented with a zero-cost super-source $s^*$ connected to every $h \in H_{k,m}$, spanning all $M_{k,m}$.
  \item Within the class of unsplittable, single-forward arborescence-based recovery plans---where any node $v\in V$ is permitted to perform in-network aggregation (with intermediate Steiner relays $v\notin A_{k,m}$ initialized to $p_v=\mathbf{0}$, $\mathcal{C}(v)=\emptyset$)---every directed in-arborescence $T^{\text{RS}}_{k,m}$ rooted at $r_{k,m}$ spanning $A_{k,m}$ preserves the partition invariant without double counting or omission.
  \item Reversing every directed arc $(u,v)\mapsto (v,u)$ maps any valid RS in-arborescence $T^{\text{RS}}_{k,m}$ in $G'$ bijectively onto a valid AG out-arborescence in the edge-reversed graph $G'^{\text{rev}}$ with singleton holder $H^{\text{rev}}=\{r_{k,m}\}$ and missing set $M^{\text{rev}}=A_{k,m}\setminus\{r_{k,m}\}$.
\end{enumerate}
\end{theorem}
\begin{proof}[Proof Sketch]
In AG, every $v\in M_{k,m}$ receives chunk $m$ along a unique directed path from some $h\in H_{k,m}$ in $T^{\text{AG}}_{k,m}$, guaranteeing delivery. In RS, let $T^{\text{RS}}_{k,m}$ be an in-arborescence rooted at $r_{k,m}$ spanning $A_{k,m}$, where any Steiner relay $v\notin A_{k,m}$ starts with $p_v=\mathbf{0}$ and $\mathcal{C}(v)=\emptyset$. By structural induction from leaves to root, when node $u$ receives partial sums from all children $w\in\text{ch}(u)$ and computes $p'_u = p_u + \sum_{w\in\text{ch}(u)} p'_w$, its covered set is $\mathcal{C}'(u) = \mathcal{C}(u) \sqcup \bigsqcup_{w\in\text{ch}(u)} \mathcal{C}'(w)$ because distinct child subtrees are vertex-disjoint in an in-arborescence. At the root, $\mathcal{C}'(r_{k,m}) = \bigsqcup_{u\in A_{k,m}} \mathcal{C}(u) = S_k$. (General non-tree DAGs with multi-path sub-chunk splitting can also yield valid reductions, so we restrict our structural correspondence to arborescence-based plans.) Reversing all arcs preserves connectivity, acyclicity, and exact per-arc capacity accounting ($c_{(u,v)}^{\text{rev}} = c_{(v,u)}$), establishing a bijection between valid RS in-arborescences in $G'$ and super-source AG out-arborescences in $G'^{\text{rev}}$.
\end{proof}

\subsection{Tight $\Omega(|S|)$ Bottleneck-Cut Separation and Boundary}
Why does changing logical senders or aggregators strictly beat even an \emph{optimal} centralized WAN TE solver (\textsc{FixPar+LoadTE}) that keeps original tree parents fixed? Consider any cut $(U,\bar{U})$ in $G'$ with capacity $C(U,\bar{U})=\sum_{e\in\delta^+(U)} c_e$. Under fixed parents, let $N_{\text{FixPar}}(U)$ be the number of original parent-child pairs $(p,v)$ that cross $(U,\bar{U})$. Under \textsc{ReComp}, if $H_{k,m}\cap \bar{U} \neq \emptyset$ (for AG), \emph{zero} copies of chunk $(k,m)$ need cross $(U,\bar{U})$; if $H_{k,m}\subseteq U$, at most \emph{one} copy needs cross $(U,\bar{U})$ before fanning out inside $\bar{U}$ (Figure~\ref{fig:mech}a). Symmetrically, in RS, all active holders in $A_{k,m}\cap \bar{U}$ aggregate locally inside $\bar{U}$ into a single partial sum crossing $(U,\bar{U})$ once.

\begin{theorem}[Tight $\Omega(|S|)$ Bottleneck-Cut Gap]
\label{thm:gap}
There exists a family of 2-edge-connected, uniform-capacity WAN graphs $G=(V,E)$ with single link failure $|F|=1$ such that for both AG and RS:
\[
  \frac{\mathrm{OPT}_{\text{FixPar+LoadTE}}(G')}{\mathrm{OPT}_{\text{ReComp}}(G')} = \Theta(|S|).
\]
\end{theorem}
\begin{proof}[Proof Sketch]
Construct two dense cliques $C_1, C_2$ connected by two parallel unit-capacity bridges $e_1, e_2$. Suppose the pre-failure logical tree (e.g., a star or shallow aggregation tree) places a parent in $C_1$ and $|S|-1$ missing children (AG) or active partial-sum holders (RS) in $C_2$, and bridge $e_1$ fails mid-flight. In $G'$, only $e_2$ crosses $(C_1,C_2)$. Even with optimal WAN TE, \textsc{FixPar+LoadTE} must route $\Omega(|S|)$ independent flows across $e_2$ (one per fixed parent-child edge), yielding cut lower bound $\Omega(|S|\cdot w / c_{e_2})$. In contrast, \textsc{ReComp} sends at most 1 copy across $e_2$ (or 0 if $H_{k,m}\cap C_2\neq\emptyset$) and fans out or aggregates locally inside $C_2$, yielding $O(w/c_{e_2})$---a tight $\Theta(|S|)$ separation.
\end{proof}

\textbf{Symmetric Non-Effective Boundary Conditions.} Conversely, recomposition offers zero cut advantage when, for every congested cut $(U,\bar{U})$ in $G'$:
(i) for AG, $H_{k,m}\cap\bar{U}=\emptyset$ and $N_{\text{FixPar}}(U)\le 1$; or
(ii) symmetrically for RS (with root $r_{k,m}\in U$), $|A_{k,m}\cap\bar{U}|\le 1$ (or $N_{\text{FixPar}}(U)\le 1$).
This occurs when multi-link SRLG failures strip a sparse WAN down to a near-tree with single-bridge cuts. We directly observe this RS boundary empirically on 12-node \textsc{GoogleB4} at $f=3$ in Section~\ref{sec:eval}.

\section{Unified MWU Solver and Depth-Aware Rounding}
\label{sec:algo}
Let $\mathcal{I}$ index all residual recovery items $i=(k,m)$ across all $K$ jobs (both AG in $G'$ and RS mapped via Theorem~\ref{thm:duality} to $G'^{\text{rev}}$), with demand size $w_i$ and feasible arborescence family $\mathcal{T}_i$. To account accurately for joint AG+RS capacity sharing on physical directed arcs $e\in\vec{E}'$, define the arc-mapping operator $\phi_i(u,v)=(u,v)$ if $i$ is an AG item and $\phi_i(u,v)=(v,u)$ if $i$ is an RS item (since an arc $(v,u)$ in $G'^{\text{rev}}$ consumes physical bandwidth on $(u,v)$ in $G'$). Minimizing peak physical-arc congestion $\lambda$ is the fractional packing LP:
\begin{equation}
\label{eq:lp}
  \min_{\lambda, x \ge 0}\; \lambda \quad \text{s.t.}\quad \sum_{T\in\mathcal{T}_i} x_{i,T} = 1\;\forall i,\quad \sum_{i\in\mathcal{I}}\sum_{\substack{T\in\mathcal{T}_i:\\ \phi_i(e)\in T}} w_i x_{i,T} \le \lambda c_e\;\forall e\in\vec{E}'.
\end{equation}
Because $|\mathcal{T}_i|$ is exponential in $|V|$, solving the exact multi-commodity flow LP (\textsc{OPT-LP}) becomes intractable on larger WANs. Instead, \textsc{ReComp} solves Eq.~\eqref{eq:lp} via Multiplicative Weights Updates (MWU)~\cite{pst1995,ahk2012}:
\begin{enumerate}
  \item Initialize dual link weights $\ell_e^{(0)} = 1/c_e$ for all $e\in\vec{E}'$.
  \item In round $t=1,\dots,R$, for each item $i\in\mathcal{I}$, invoke a $\rho$-approximate minimum-cost directed Steiner arborescence oracle under link costs $\ell_{\phi_i^{-1}(e')}^{(t)}$ to select tree $T_i^{(t)}$. In all experiments, we use a fast greedy shortest-path insertion oracle for millisecond scalability (exact Dreyfus-Wagner~\cite{dw1971} provides $\rho=1$ when $|S_k|\le 6$).
  \item Update dual weights $\ell_e^{(t+1)} = \ell_e^{(t)} \exp\bigl(\eta \cdot \frac{1}{c_e}\sum_{i:\,\phi_i(e)\in T_i^{(t)}} w_i\bigr)$ and normalize.
\end{enumerate}

\begin{theorem}[MWU Fractional Convergence]
\label{thm:mwu}
Define the dimensionless normalized width $\omega \triangleq \max_{e\in\vec{E}'} \frac{\sum_{i\in\mathcal{I}} w_i}{\lambda^* c_e}$. With a $\rho$-approximate minimum-cost arborescence oracle and step size $\eta = \Theta(\varepsilon / (\omega \lambda^*))$, MWU converges in $R = O\bigl(\frac{\omega \ln |\vec{E}'|}{\varepsilon^2}\bigr)$ rounds to a fractional packing with peak congestion at most $\rho(1+\varepsilon)\lambda^*$.
\end{theorem}

\textbf{Practical Implementation Scope.} Theorem~\ref{thm:mwu} applies to the fractional packing relaxation~\eqref{eq:lp} equipped with a $\rho$-approximate Steiner oracle. Our practical solver uses greedy shortest-path insertion to generate candidate trees and rounds each item to a single integral arborescence; while this heuristic rounding does not inherit the worst-case fractional approximation guarantee, Section~\ref{sec:eval} demonstrates empirically that its realized peak congestion stays within 0.0\%--0.2\% of the exact \textsc{OPT-LP} congestion lower bound on 4 of 5 LP-tractable topologies.

\textbf{Depth-Aware Tie-Breaking Rounding.} Pure congestion minimization can produce valid arborescences with long serial hop chains, inflating maximum job completion time (\textsc{MaxBCT}) due to store-and-forward pipeline dependencies. Penalizing depth \emph{inside} the dual oracle distorts congestion pricing and degrades mean BCT. Instead, \textsc{ReComp} keeps MWU dual pricing pure and applies \textbf{depth-aware tie-breaking during sequential integral rounding}: processing items $i\in\mathcal{I}$ in descending demand order, let $\hat{\lambda}_i(T)$ be the resulting peak physical-arc congestion if tree $T\in\text{supp}(x_i)$ is selected given prior rounded decisions, and let $\hat{\lambda}_i^* = \min_{T\in\text{supp}(x_i)} \hat{\lambda}_i(T)$. Among all near-optimal candidate trees satisfying $\hat{\lambda}_i(T) \le 1.02\,\hat{\lambda}_i^*$, \textsc{ReComp} selects the tree with minimum DAG depth.

\section{Zero-Stall Byte-Range Handoff Protocol}
\label{sec:proto}
When $d_{\text{ctrl}} \in [50,200]$\,ms, waiting for the centralized MWU plan stalls all links for $d_{\text{ctrl}} - d_{\text{local}}$ (Figure~\ref{fig:mech}b). \textsc{ReComp} eliminates this idle window via a two-phase protocol:
\begin{itemize}
  \item \textbf{Phase 1 ($[t_f+d_{\text{local}}, t_f+d_{\text{ctrl}}]$):} Sites immediately execute local \textsc{HotRepair-WAN} over pre-computed backup paths under \texttt{epoch = 1}. For AG, receivers stream chunk bytes sequentially into local buffers; for RS, active nodes stream completed sub-chunks/chunks along backup paths toward original parents.
  \item \textbf{Phase 2 ($t \ge t_f+d_{\text{ctrl}}$):} Upon receiving the global MWU plan, each node increments \texttt{epoch = 2} and fences stale \texttt{epoch = 1} frames. For AG, each receiver $v$ records its contiguous received byte offset $x_v \in [0, L]$ ($L \triangleq w_{k,m}$) and issues \texttt{RESUME(chunk, offset=$x_v$, epoch=2)} to its new MWU parent $p^*$, pulling strictly the remaining byte suffix $[x_v, L)$. If $v$ is also chosen as an intermediate relay in Phase 2, it immediately forwards its cached prefix $[0, x_v)$ downstream while pipelining $[x_v, L)$ as bytes arrive. For RS, the controller uses the Phase-1 bitmask snapshot (I3--I5) to determine the exact surviving active partial-sum set $A_{k,m}$ and transitions remaining holders to their MWU in-arborescence parents without losing or double-counting completed merges.
\end{itemize}

\begin{proposition}[Zero-Duplicate Progress Preservation \& Residual Demand Contraction]
\label{prop:zerostall}
Under invariants I1--I2, every byte delivered during Phase 1 ($[t_f+d_{\text{local}},\, t_f+d_{\text{ctrl}}]$) is preserved with $0$\,B duplication and monotonically contracts each receiver $v$'s residual demand entering Phase 2 from $L$ to $L - x_v \le L$. Because switching from a Phase-1 backup tree to a different Phase-2 global tree can alter path lengths or DAG dependency depth, residual demand contraction alone does not unconditionally guarantee strictly lower completion time; however, whenever Phase 2 preserves the same delivery tree (or Phase-1 transfers reduce demand on the Phase-2 bottleneck cut without inducing congestion beyond $d_{\text{ctrl}}$), fluid-model completion time is no greater than ($\le$) \textsc{ReComp-Stalled}.
\end{proposition}

\textbf{Safety Invariants (I1--I5) for Full AllReduce.} To guarantee zero data loss and zero double counting under asynchronous control planes and packet drops, \textsc{ReComp} enforces:
(I1) \emph{Epoch Fencing}: receivers drop any frame with $\text{epoch} < \text{cur\_epoch}$;
(I2) \emph{Contiguous Byte-Range Offset}: AG handoffs resume strictly at $x_v$, guaranteeing $0$\,B duplicate payload;
(I3) \emph{Bitmask-Guarded Atomic RS Merge}: every RS partial sum carries a bitmask $\text{cov}[u]\in\{0,1\}^{|S_k|}$ and a parent merges child $w$'s payload iff $\text{cov}[p] \mathbin{\&} \text{cov}[w] == 0$, atomically setting $\text{cov}[p] \leftarrow \text{cov}[p] \mid \text{cov}[w]$;
(I4) \emph{Lost-\texttt{COMMIT\_ACK} Split-Brain Resolution}: bitmasks piggyback on failure/switch heartbeats with zero extra RTT; if a child commits its partial sum to an old parent $p_{\text{old}}$ but the acknowledgment is lost before epoch switch, the controller checks $\text{cov}[u] \mathbin{\&} \text{cov}[p_{\text{old}}] == \text{cov}[u]$ and issues \texttt{FENCE\_ABSORB($u$, epoch+1)} to retire $u$ without re-adding its contribution;
(I5) \emph{Partition Conservation}: $\bigsqcup_{u\in A_{k,m}} \text{cov}[u] = S_k$ holds across every epoch transition.

\section{Evaluation}
\label{sec:eval}

\subsection{Experimental Setup and Baselines}
All experiments were executed on a 32-core Linux server (125\,GiB RAM, Python/NumPy/SciPy 1.16.2 with HiGHS LP solver, and \texttt{ns-3.42}). We evaluate 8 WAN graphs spanning 11 to 50 nodes: five published backbone topology structures from Topology Zoo / literature (Abilene-11, GoogleB4-12, NSFNET-14, ATT-20, GEANT-22) paired with synthetic link capacities (10--100\,Gbps) and propagation delays (5--35\,ms), plus three synthetic multi-region WAN graphs (USCarrier-28, Global-36, LargeWAN-50). Each trial runs $K\in\{6,8\}$ concurrent jobs with $|S_k|\in\{5,6\}$, 2048\,MB tensors (512\,MB for $d_{\text{ctrl}}$ sensitivity), and $d_{\text{local}}=25$\,ms. Mid-flight failure states $(H_{k,m}, A_{k,m})$ at $t_f$ are generated by executing pre-failure shortest-path collective trees to randomized partial progress before injecting a link or correlated SRLG cut. \textsc{ReComp}'s MWU solver uses $R=30$ rounds, $\varepsilon=0.15$, and greedy shortest-path Steiner insertion; notably, all reported MWU runtimes (including 56.3\,ms at 50 nodes) are measured in single-threaded pure Python---a C++/Rust controller implementation would reduce this to single-digit milliseconds.

We evaluate \textsc{ReComp} (Zero-Stall + Depth-Aware MWU) alongside its ablations \textsc{ReComp-Stalled} (no Zero-Stall) and \textsc{ReComp-PureMWU} (stalled, without depth rounding) against three baselines:
\begin{enumerate}
  \item \textbf{\textsc{HotRepair-WAN}:} WAN adaptation of R2CC's~\cite{r2cc} in-flight suffix-replay failover (fixed logical parents, shortest backup path, $d_{\text{local}}=25$\,ms).
  \item \textbf{\textsc{FixPar+LoadTE}:} Strong anti-strawman baseline keeping original logical parents fixed while granting full centralized cross-job WAN load-aware TE.
  \item \textbf{\textsc{OPT-LP}:} Exact multi-commodity arborescence peak-congestion lower bound solved via HiGHS (intractable for $|V|\ge 28$ due to exponential tree/flow variables).
\end{enumerate}
Throughout Section~\ref{sec:eval}, positive percentages (``+X\%'') denote BCT speedup (time reduction) relative to the named baseline, and negative percentages (``$-$X\%'') denote traffic or packet-drop reductions.

\subsection{8-Topology Generalization and Solver Scalability}
\begin{figure*}[!t]
  \centering
  \includegraphics[width=0.95\textwidth]{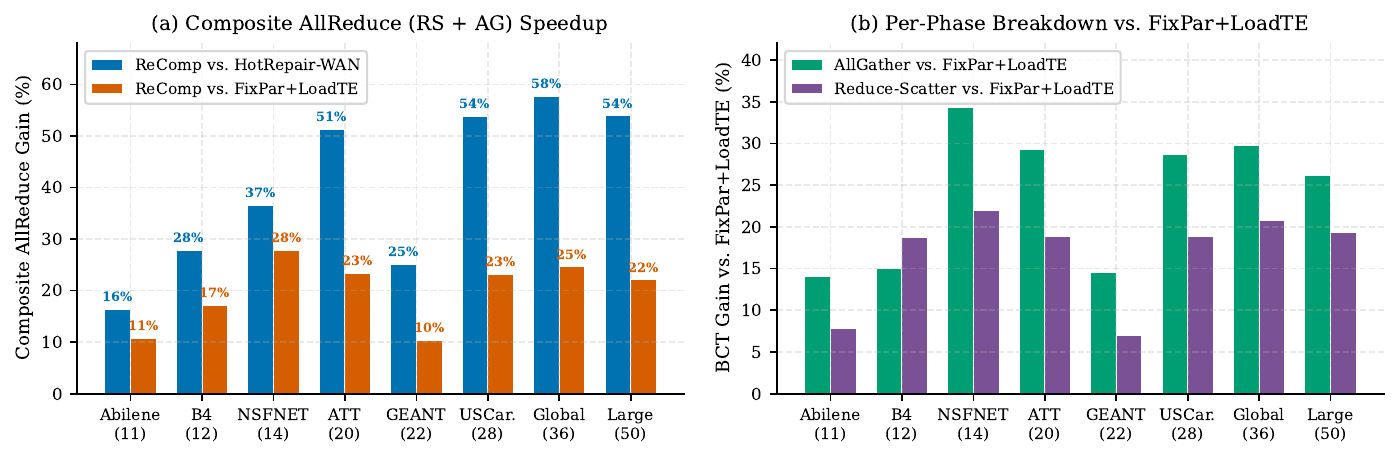}
  \caption{8-topology generalization ($d_{\text{ctrl}}=100$\,ms, $f=1$, 15 trials, 2048\,MB). Composite AllReduce time is the sum of separately evaluated Reduce-Scatter and AllGather recovery times (\textsc{RS+AG}).}
  \label{fig:8topo}
\end{figure*}

\begin{figure}[!htbp]
  \centering
  \includegraphics[width=\linewidth]{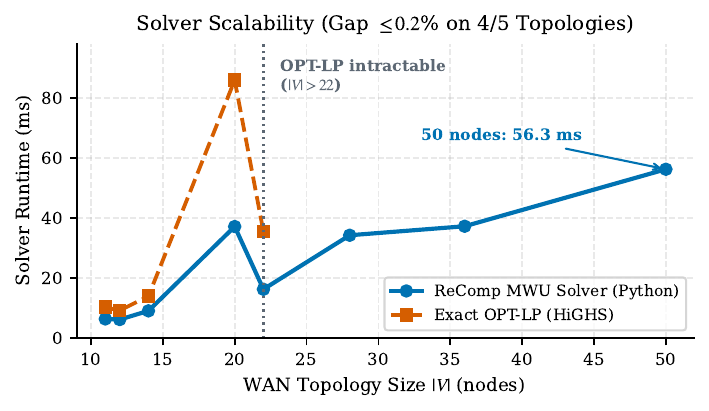}
  \caption{\textsc{ReComp} MWU solver vs.\ exact HiGHS \textsc{OPT-LP} runtime across 11--50 node WANs.}
  \label{fig:scale}
\end{figure}

Table~\ref{tab:8topo} and Figure~\ref{fig:8topo} summarize performance across all 8 WAN topologies ($d_{\text{ctrl}}=100$\,ms, $f=1$, 15 trials). Here, composite AllReduce completion time is the sum of separately evaluated RS and AG recovery times. Across all 8 topologies, \textsc{ReComp} reduces composite AllReduce recovery time by \textbf{16.3\%--57.7\%} over \textsc{HotRepair-WAN} (mean +40.3\%) and \textbf{10.3\%--27.8\%} over \textsc{FixPar+LoadTE} (mean +19.9\%). On 4 of the 5 LP-tractable topologies ($|V|\le 22$), MWU's peak-congestion lower bound is within \textbf{0.0\%--0.2\%} of exact \textsc{OPT-LP} (+5.5\% on dense ATT-20 due to greedy Steiner oracle approximation on dense meshes), while scaling smoothly to 50-node \textsc{LargeWAN-50} in just \textbf{56.3\,ms} (Figure~\ref{fig:scale}).

\begin{table}[!htbp]
\centering
\caption{8-Topology Generalization ($d_{\text{ctrl}}=100$\,ms, $f=1$, 15 trials). Abbreviations: HR = \textsc{HotRepair-WAN}, TE = \textsc{FixPar+LoadTE}, E2E = composite RS+AG speedup, MWU = pure-Python solver time, Gap = MWU vs.\ exact \textsc{OPT-LP} peak-congestion lower bound (``--'' indicates \textsc{OPT-LP} intractability at $|V|\ge 28$).}
\label{tab:8topo}
\resizebox{\linewidth}{!}{%
\begin{tabular}{lrrrrrrrrr}
\toprule
Topology & $|V|$ & AG/HR & AG/TE & RS/HR & RS/TE & E2E/HR & E2E/TE & MWU & Gap \\
\midrule
Abilene-11   & 11 & +17.8\% & +14.1\% & +15.1\% &  +7.8\% & +16.3\% & +10.7\% &  6.4\,ms & 0.0\% \\
GoogleB4-12  & 12 & +18.9\% & +15.0\% & +33.1\% & +18.7\% & +27.8\% & +17.2\% &  6.2\,ms & 0.0\% \\
NSFNET-14    & 14 & +41.2\% & +34.3\% & +32.6\% & +22.0\% & +36.6\% & +27.8\% &  9.1\,ms & +0.2\% \\
ATT-20       & 20 & +52.5\% & +29.3\% & +50.4\% & +18.9\% & +51.3\% & +23.4\% & 37.2\,ms & +5.5\% \\
GEANT-22     & 22 & +30.0\% & +14.5\% & +21.1\% &  +7.0\% & +25.1\% & +10.3\% & 16.3\,ms & 0.0\% \\
USCarrier-28 & 28 & +54.6\% & +28.7\% & +53.2\% & +18.9\% & +53.8\% & +23.2\% & 34.3\,ms & -- \\
Global-36    & 36 & +57.3\% & +29.7\% & +57.9\% & +20.8\% & +57.7\% & +24.6\% & 37.3\,ms & -- \\
LargeWAN-50  & 50 & +55.5\% & +26.1\% & +52.7\% & +19.3\% & +53.9\% & +22.1\% & 56.3\,ms & -- \\
\bottomrule
\end{tabular}}
\end{table}

\subsection{Time--Traffic Pareto Dominance and Scheduler Orthogonality}
\begin{figure*}[!t]
  \centering
  \includegraphics[width=0.95\textwidth]{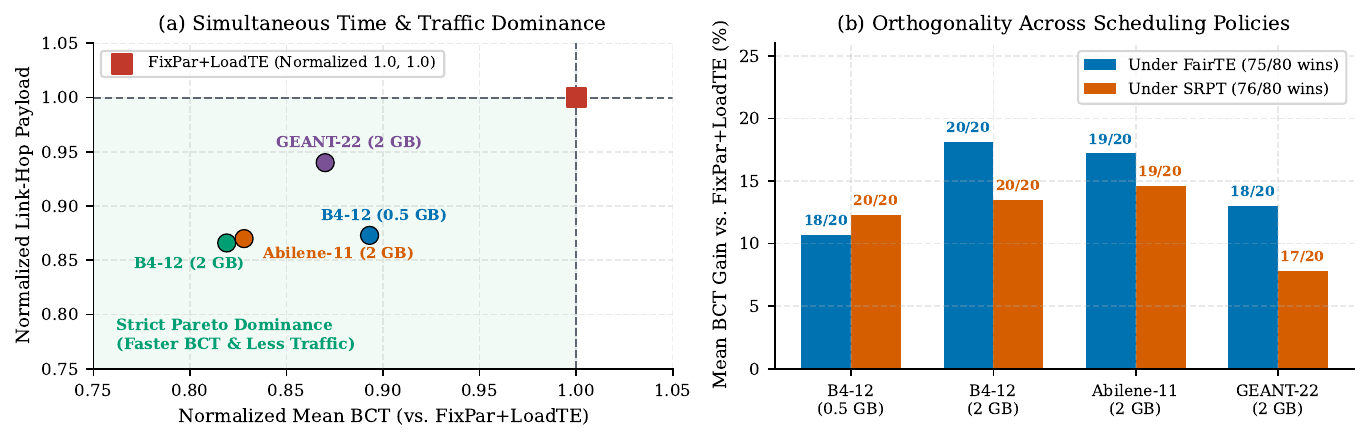}
  \caption{(a) Simultaneous BCT and link-hop payload dominance over \textsc{FixPar+LoadTE} across four workloads (20 trials each). (b) Consistent gains and trial win rates under both \textsc{FairTE} (75/80 wins) and \textsc{SRPT} (76/80 wins) cross-job schedulers.}
  \label{fig:pareto}
\end{figure*}

Figure~\ref{fig:pareto}a plots normalized mean BCT against normalized link-hop payload relative to \textsc{FixPar+LoadTE} across four workloads (20 trials each). Because multi-source recomposition pulls from closer holders on the same side of the cut rather than detouring fixed parents over longer paths, \textsc{ReComp} strictly Pareto-dominates \textsc{FixPar+LoadTE}---simultaneously reducing completion time by 10.7\%--18.1\% and link-hop payload by 6.0\%--13.4\%. Figure~\ref{fig:pareto}b confirms orthogonality to the cross-job scheduler, winning \textbf{75/80} trials under \textsc{FairTE} and \textbf{76/80} trials under \textsc{SRPT}.

\subsection{Tail Latency and Depth-Aware Rounding Ablation}
\begin{figure*}[!t]
  \centering
  \includegraphics[width=0.95\textwidth]{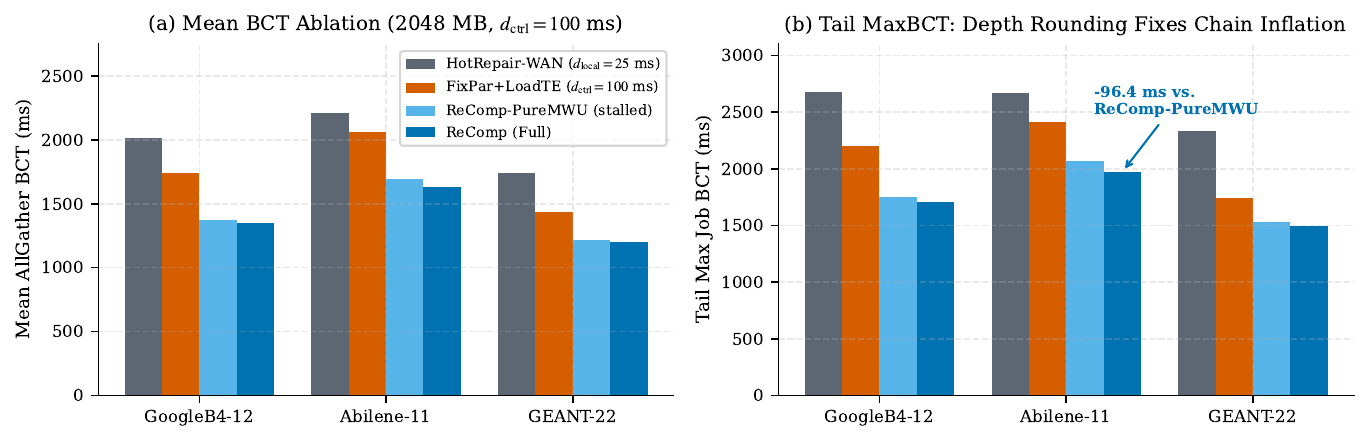}
  \caption{Mean and tail (\textsc{MaxBCT}) ablation on 2048\,MB AllGather ($d_{\text{ctrl}}=100$\,ms, 20 trials). Depth-aware tie-breaking rounding eliminates serial hop-chain inflation on \textsc{Abilene-11} ($-96.4$\,ms tail reduction vs.\ \textsc{ReComp-PureMWU}).}
  \label{fig:tail}
\end{figure*}

Figure~\ref{fig:tail} isolates depth-aware tie-breaking rounding and zero-stall handoff on 2048\,MB workloads ($d_{\text{ctrl}}=100$\,ms, 20 trials). While \textsc{ReComp-PureMWU} already beats \textsc{FixPar+LoadTE} on mean BCT, pure congestion minimization occasionally forms deeper serial trees that inflate tail \textsc{MaxBCT}. Adding 2\%-tolerance depth-aware rounding together with zero-stall $[x,L)$ handoff (\textsc{ReComp}) cuts tail \textsc{MaxBCT} by \textbf{96.4\,ms} on \textsc{Abilene-11} (2067.0 $\to$ 1970.6\,ms), \textbf{37.7\,ms} on \textsc{GoogleB4-12} (1747.9 $\to$ 1710.2\,ms), and \textbf{34.9\,ms} on \textsc{GEANT-22} (1530.4 $\to$ 1495.5\,ms).

\subsection{Correlated Multi-Link Failure Stress Tests ($f=1,2,3$)}
\begin{figure*}[!t]
  \centering
  \includegraphics[width=0.95\textwidth]{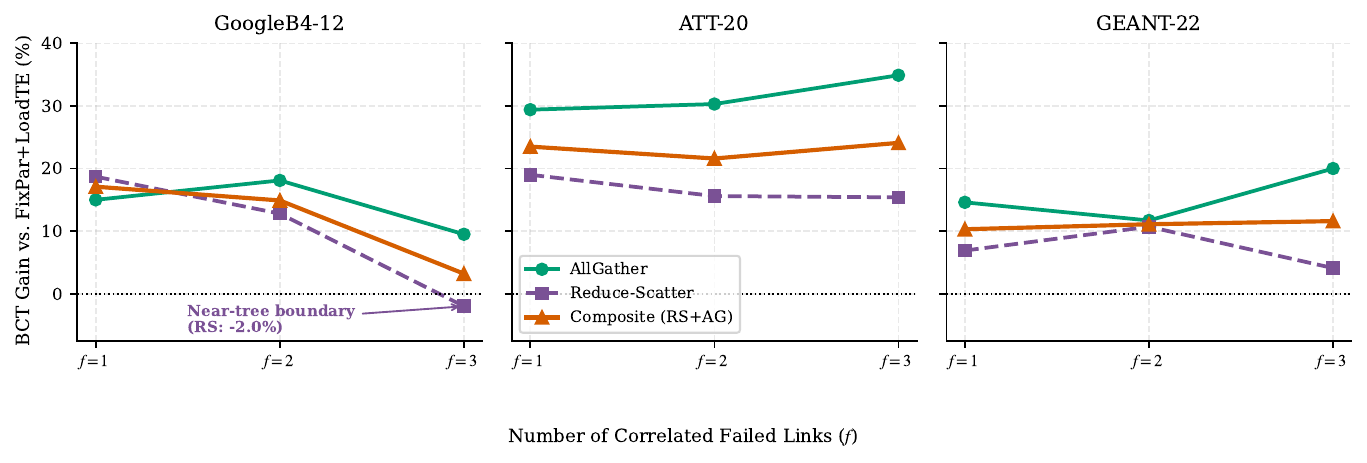}
  \caption{Correlated multi-link (SRLG-inspired) failure stress tests ($f=1,2,3$ incident links, $d_{\text{ctrl}}=100$\,ms, 15 trials). On sparse 12-node \textsc{GoogleB4-12}, $f=3$ exposes the predicted near-tree RS boundary (RS: $-2.0\%$), whereas richer topologies (\textsc{ATT-20}, \textsc{GEANT-22}) sustain high gains.}
  \label{fig:srlg}
\end{figure*}

Figure~\ref{fig:srlg} evaluates correlated multi-link (SRLG-inspired) failure stress tests that simultaneously sever $f\in\{1,2,3\}$ incident links at a shared node while preserving graph connectivity (as a controlled stress test rather than carrier conduit-level SRLG logs). On well-connected topologies (\textsc{ATT-20} and \textsc{GEANT-22}), composite gains vs.\ \textsc{FixPar+LoadTE} remain strong at $f=3$ (\textbf{+24.1\%} and \textbf{+11.6\%}, with AG reaching \textbf{+34.9\%} and \textbf{+20.0\%}). On sparse 12-node \textsc{GoogleB4-12} (19 edges), cutting 3 correlated edges leaves a near-tree residual topology with single-bridge cuts; exactly as predicted by Section~\ref{sec:theory}'s symmetric RS boundary, RS gain drops to \textbf{$-2.0\%$}, while AG retains +9.5\% and composite AllReduce remains positive (+3.2\%).

\subsection{Control-Plane RTT Sensitivity and Zero-Stall Ablation}
\begin{figure}[!htbp]
  \centering
  \includegraphics[width=\linewidth]{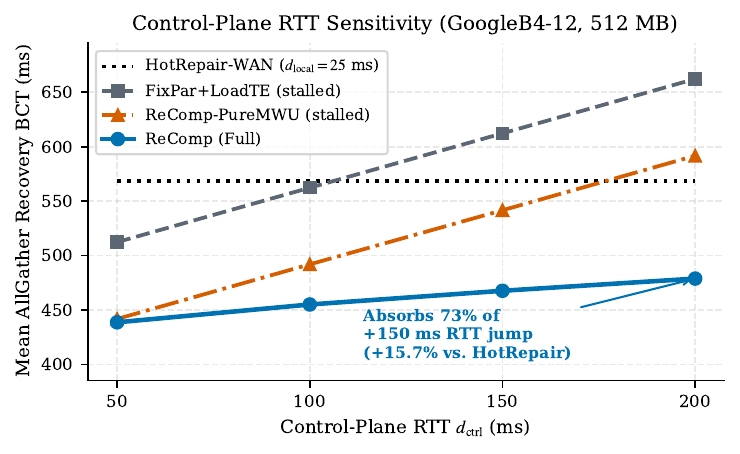}
  \caption{Control-plane RTT sensitivity ($d_{\text{ctrl}}\in[50,200]$\,ms, \textsc{GoogleB4-12}, 512\,MB, 20 trials).}
  \label{fig:dctrl}
\end{figure}

Figure~\ref{fig:dctrl} sweeps $d_{\text{ctrl}}$ from 50 to 200\,ms on \textsc{GoogleB4-12} (512\,MB, 20 trials). Both stalled \textsc{FixPar+LoadTE} and \textsc{ReComp-PureMWU} degrade linearly with $d_{\text{ctrl}}$, becoming slower than \textsc{HotRepair-WAN} (568.2\,ms) at $d_{\text{ctrl}}=200$\,ms (662.3\,ms and 591.7\,ms). In contrast, \textsc{ReComp} increases by only 40.2\,ms across the +150\,ms RTT jump (438.6 $\to$ 478.8\,ms)---absorbing \textbf{73\%} of the added control-plane latency---and outperforms \textsc{HotRepair-WAN} by \textbf{+15.7\%} and \textsc{FixPar+LoadTE} by \textbf{+27.7\%} even at $d_{\text{ctrl}}=200$\,ms. Note also that even if \textsc{FixPar+LoadTE} were augmented with our Zero-Stall $[x,L)$ handoff (\textsc{ZeroStall+FixPar+LoadTE}), it could only mask the $d_{\text{ctrl}}-d_{\text{local}}$ stall and still could not escape Theorem~\ref{thm:gap}'s $\Omega(|S|)$ bottleneck-cut lower bound; thus \textsc{ReComp}'s primary topological recomposition gain (10.3\%--27.8\% in Table~\ref{tab:8topo}, matching \textsc{ReComp-PureMWU} vs.\ \textsc{FixPar+LoadTE}) remains fully intact, with Zero-Stall providing an additive latency-masking benefit.

\subsection{Protocol Verification, TCP Prototype, and \texttt{ns-3.42} Validation}
\begin{figure*}[!t]
  \centering
  \includegraphics[width=0.90\textwidth]{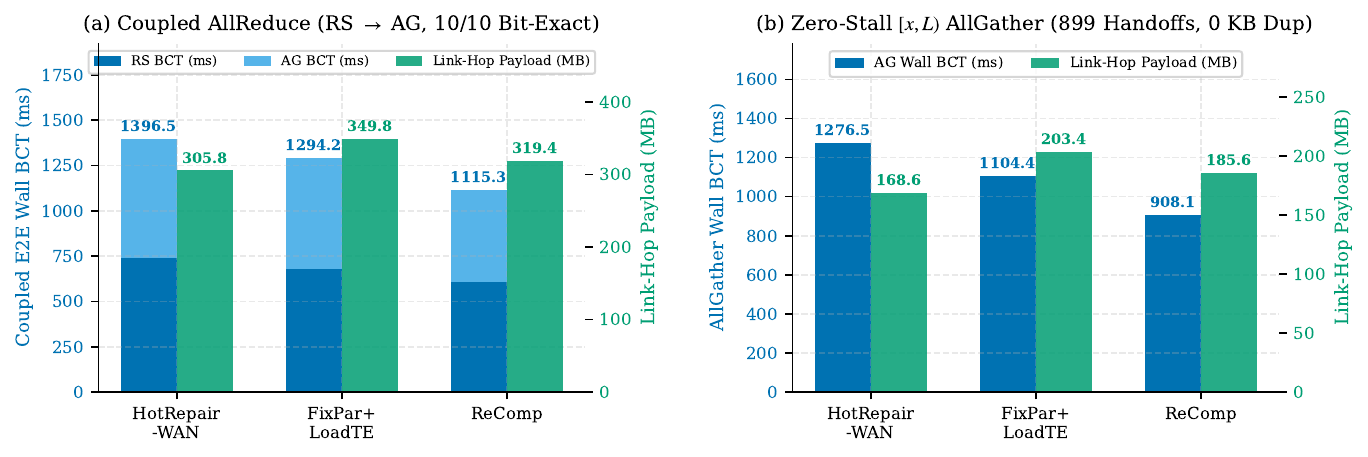}
  \caption{Local loopback Linux TCP socket prototype + userspace WAN emulator on \textsc{GoogleB4-12} (10 trials each): (a) coupled end-to-end AllReduce (\textsc{RS}$\to$\textsc{AG}, 10/10 bit-exact, 3,072 \texttt{cov\_mask} merges, 0 kernel retransmissions); (b) Zero-Stall $[x,L)$ AllGather (10/10 bit-exact, 899 handoffs, 0.0\,KB duplicate payload).}
  \label{fig:tcp_dual}
\end{figure*}

\begin{figure*}[!t]
  \centering
  \includegraphics[width=0.90\textwidth]{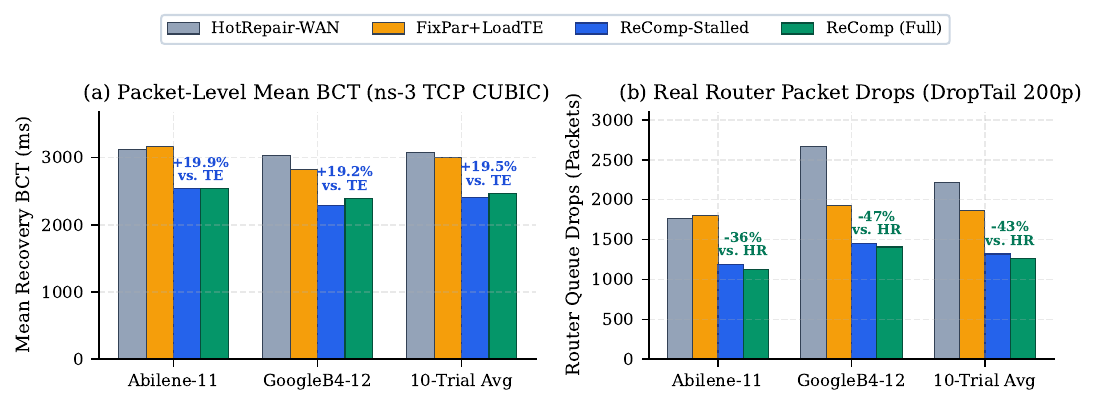}
  \caption{Packet-level \texttt{ns-3.42} validation (\texttt{TCP CUBIC}, 200-packet \texttt{DropTailQueue}, \texttt{FlowMonitor} across 40 runs on \textsc{Abilene-11} and \textsc{GoogleB4-12}, $d_{\text{ctrl}}{=}100$\,ms). (a) \textsc{ReComp-Stalled} and \textsc{ReComp} achieve \textbf{+19.5\%} and \textbf{+17.7\%} Mean BCT speedup vs.\ \textsc{FixPar+LoadTE} (\textbf{+21.6\%} and \textbf{+19.8\%} vs.\ \textsc{HotRepair-WAN}). (b) Relieving bottleneck corridors cuts real router queue drops by \textbf{40.3\%--42.8\%} vs.\ \textsc{HotRepair-WAN} (\textbf{29.1\%--32.0\%} vs.\ \textsc{FixPar+LoadTE}).}
  \label{fig:ns3_eval}
\end{figure*}

\textbf{Discrete-Event AllReduce Verifier.} We verified invariants I1--I5 in a discrete-event verifier running full end-to-end AllReduce (\textsc{RS+AG}) on exact \texttt{int64} tensors under randomized mid-flight failures, parent switches, and injected \texttt{COMMIT\_ACK} losses. Across \textbf{100/100 trials}, every participant produced bit-exact AllReduce outputs (0 errors) across 120 RS re-parentings, 161 AG re-parentings, 1,215 byte-range handoffs, 136 lost-\texttt{COMMIT\_ACK} split-brain resolutions, and 1,215 fenced stale-epoch frames.

\textbf{Loopback Linux TCP Prototype with Userspace WAN Emulator.} To validate coupled AllReduce and $[x,L)$ handoff under real OS TCP framing and backpressure without privileged kernel \texttt{tc} access, we built a local loopback (\texttt{127.0.0.1}) Linux TCP socket prototype paired with a userspace per-directed-link token-bucket and propagation-delay WAN emulator (64\,KB framed \texttt{int64} streams), reading kernel \texttt{TCP\_INFO} (\texttt{tcpi\_bytes\_acked}, \texttt{tcpi\_total\_retrans}) per socket:
\begin{itemize}
  \item \textbf{Coupled End-to-End AllReduce (\textsc{RS}$\to$\textsc{AG}, Figure~\ref{fig:tcp_dual}a):} Across 10 trials on \textsc{GoogleB4-12} where AG directly broadcasts RS's reduced \texttt{int64} chunks, \textsc{ReComp} completes in \textbf{1115.3\,ms} (RS 605.8 + AG 509.5\,ms), outperforming \textsc{HotRepair-WAN} (1396.5\,ms, \textbf{+20.1\%}) and \textsc{FixPar+LoadTE} (1294.2\,ms, \textbf{+13.8\%}). Emulated link-hop payload volume is \textbf{319.4\,MB}---\textbf{8.7\% less} than \textsc{FixPar+LoadTE} (349.8\,MB)---while kernel \texttt{TCP\_INFO} confirms 174.3--175.4\,MB acknowledged bytes and \textbf{0} kernel retransmissions. All 10/10 trials verified \textbf{100\% bit-exact} \texttt{int64} sums across \textbf{3,072} atomic \texttt{cov\_mask} merges.
  \item \textbf{AllGather Zero-Stall $[x,L)$ Handoff (Figure~\ref{fig:tcp_dual}b):} Across 10 AllGather trials on \textsc{GoogleB4-12} (512\,KB/chunk), \textsc{ReComp} achieves \textbf{908.1\,ms} wall-clock BCT vs.\ 1276.5\,ms for \textsc{HotRepair-WAN} (\textbf{+28.9\%}) and 1104.4\,ms for \textsc{FixPar+LoadTE} (\textbf{+17.8\%}), cutting link-hop payload by \textbf{8.7\%} vs.\ \textsc{FixPar+LoadTE} (185.6 vs.\ 203.4\,MB) with \textbf{100\% bit-exact} outputs across \textbf{899} live $[x,L)$ handoffs and \textbf{0.0\,KB} duplicate payload.
\end{itemize}

\textbf{Packet-Level \texttt{ns-3.42} Validation (\texttt{TCP CUBIC} \& Router Queues).} To verify that our gains hold under real TCP congestion control, finite router buffers, and packet drops, we built an \texttt{ns-3.42} packet-level simulator using \texttt{TcpCubic}, per-link 200-packet \texttt{DropTailQueue}, explicit per-flow \texttt{/32} static TE routes, DAG-triggered transfers, and \texttt{FlowMonitor} wire-level telemetry across 40 runs (5 trials $\times$ 4 methods on \textsc{Abilene-11} and \textsc{GoogleB4-12}, $d_{\text{ctrl}}{=}100$\,ms; Figure~\ref{fig:ns3_eval}). Every run achieved 100\% flow completion. Averaged across all 10 trials, \textsc{ReComp-Stalled} cuts Mean BCT to \textbf{2409.4\,ms} (Max BCT \textbf{3169.3\,ms}) vs.\ 3072.7\,ms (4127.4\,ms) for \textsc{HotRepair-WAN} (\textbf{+21.6\%} Mean, \textbf{+23.2\%} Max) and 2994.9\,ms (3907.9\,ms) for \textsc{FixPar+LoadTE} (\textbf{+19.5\%} Mean, \textbf{+18.9\%} Max), while slashing real router packet drops by \textbf{40.3\%} vs.\ \textsc{HotRepair-WAN} (1,320 vs.\ 2,210 packets, 0.51\% vs.\ 0.81\%) and \textbf{29.1\%} vs.\ \textsc{FixPar+LoadTE} (1,861 packets).

Notably, while full \textsc{ReComp} achieves \textbf{+19.8\%} / \textbf{+17.7\%} Mean BCT speedup (2463.8\,ms), the \textbf{lowest overall packet loss} (\textbf{1,265} packets, \textbf{0.49\%}, \textbf{42.8\% fewer} vs.\ \textsc{HotRepair-WAN}), and the \textbf{lowest \textsc{GoogleB4-12} tail Max BCT} (\textbf{3157.8\,ms}) across 367 live $[x,L)$ handoffs and 376 seamless TCP socket reuses, its mean BCT is 54.4\,ms higher than \textsc{ReComp-Stalled}. This reveals a practical packet-level trade-off consistent with the caveat in Proposition~\ref{prop:zerostall}: when $d_{\text{ctrl}}{=}100$\,ms accounts for only $\sim$4\% of a 2.4\,s \texttt{TCP CUBIC} transfer, transient queuing on sub-optimal Phase-1 backup paths and TCP congestion-window re-ramp across 367 live handoffs slightly outweigh the 75\,ms head start. Thus, topology recomposition drives the primary gain at multi-second transfers, whereas zero-stall handoffs yield their largest incremental speedup when $d_{\text{ctrl}}$ represents a substantial fraction of recovery time (Figure~\ref{fig:dctrl}). Evaluating over live multi-region cloud WAN testbeds remains future work.

\section{Related Work}
\textbf{Fault-Tolerant Collectives \& Training.} R2CC~\cite{r2cc} pioneers lossless in-flight HotRepair and post-recovery load balancing over multi-NIC RDMA clusters; \textsc{ReComp} complements R2CC by addressing internal WAN corridor cuts, mid-flight parent recomposition, and multi-job contention under large $d_{\text{ctrl}}$. PCCL~\cite{pccl} handles dynamic peer churn over WANs, but aborts and discards partial collective progress (\texttt{HandleAbortAndReturn}) upon I/O failure rather than preserving in-flight bytes. Systems such as Oobleck~\cite{oobleck} and D\'{e}j\`{a}Vu~\cite{dejavu} provide resilient pipeline templates or KV-cache streaming at the training/serving framework layer, orthogonal to in-flight collective recovery.

\textbf{Collective Synthesis \& Spanning-Tree Packing.} Blink~\cite{blink} packs spanning trees via MWU to accelerate collective communication over heterogeneous intra-datacenter NVLink/PCIe topologies, and TACCL~\cite{taccl} synthesizes collective schedules from communication sketches. Unlike Blink and TACCL, which target static failure-free datacenter topologies, \textsc{ReComp} handles multi-job WAN contention, mid-flight residual holder/partial-sum states via edge-reversal duality, and byte-range $[x,L)$ handoffs under hundred-millisecond $d_{\text{ctrl}}$.

\textbf{WAN Traffic Engineering \& Collective Optimization.} Software-driven WAN TE systems---including B4~\cite{b4}, SWAN~\cite{swan}, FFC~\cite{ffc}, optical restoration-aware ARROW~\cite{arrow}, and probabilistic-capacity HEDGE~\cite{hedge}---optimize point-to-point flows under link, SRLG, and capacity-uncertainty events but treat logical source-destination pairs as immutable. Recent WAN collective optimizers such as TE-CCL~\cite{teccl}, MCCS~\cite{mccs}, and GeoOrchestra~\cite{geoorchestra} optimize steady-state or heterogeneous geo-distributed schedules, but do not address progress-preserving mid-flight recovery of partially completed multi-job collectives.

\section{Conclusion}
We presented \textsc{ReComp}, a unified theoretical, algorithmic, and protocol framework for progress-preserving multi-job collective recovery over shared WANs. By uniting AllGather and Reduce-Scatter recovery via edge-reversal duality, solving joint cross-job arborescence packing in milliseconds via depth-aware MWU, and masking wide-area control latency with zero-stall $[x,L)$ handoffs, \textsc{ReComp} delivers consistent double-digit BCT speedups and over 40\% router packet-drop reductions across fluid simulations, a bit-exact Linux TCP prototype, and packet-level \texttt{ns-3.42} evaluations.

\end{document}